\documentclass[prl, twocolumn, preprintnumbers,amsmath,amssymb,superscriptaddress,longbibliography]{revtex4-2}
\usepackage{graphicx}
\usepackage{dcolumn}
\usepackage{bm}
\usepackage{subfigure}
\usepackage{multirow}
\usepackage{amsmath}
\usepackage{color,soul}
\usepackage[font=footnotesize, justification=raggedright,singlelinecheck=false]{caption}
\usepackage[colorlinks=true, linkcolor=blue, urlcolor=blue, citecolor=blue]{hyperref}

\begin{document}

\title{3D Mechanical Structures with Duality-Induced Hidden Symmetry}

\author{Ji-Dong Hu}
\affiliation{National Laboratory of Solid State Microstructures,  Nanjing University,  Nanjing 210093, China}
\affiliation{Collaborative Innovation Center of Advanced Microstructures and School of Physics,  Nanjing University,  Nanjing 210093, China}
\affiliation{Jiangsu Physical Science Research Center, Nanjing 210093, China}

\author{Yu-Qiang Ma}
\email{myqiang@nju.edu.cn}
\affiliation{National Laboratory of Solid State Microstructures,  Nanjing University,  Nanjing 210093, China}
\affiliation{Collaborative Innovation Center of Advanced Microstructures and School of Physics,  Nanjing University,  Nanjing 210093, China}
\affiliation{Jiangsu Physical Science Research Center, Nanjing 210093, China}
\affiliation{Hefei National Laboratory, Shanghai 201315, China}

\author{Qun-Li Lei}
\email{lql@nju.edu.cn}
\affiliation{National Laboratory of Solid State Microstructures,  Nanjing University,  Nanjing 210093, China}
\affiliation{Collaborative Innovation Center of Advanced Microstructures and School of Physics,  Nanjing University,  Nanjing 210093, China}
\affiliation{Jiangsu Physical Science Research Center, Nanjing 210093, China}

\date{\today}

\begin{abstract}
Hidden symmetries offer an alternative route to band degeneracies and novel physical phenomena beyond the standard symmetry paradigm. In mechanics, however, duality-induced hidden symmetries have so far been realized only in two-dimensional frames, and their extension to three dimensions remains an open challenge. Here we achieve this extension by coupling a dual pair of mechanical configurations related by isospectral rotation. The resulting structures exhibit Kramers-like degeneracies and reveal rich topological and non-Abelian phenomena. In a  cubic network, we show that breaking the hidden symmetry splits fourfold-degenerate Dirac nodal lines into double-helical pairs of Weyl nodal lines with drumhead surface states. In a transformable stacked kagome network, a global soft deformation drives the system across a self-dual point, converting a Dirac semimetal into a Weyl semimetal, while the duality maps each topological surface state to the opposite boundary. The same network realizes 3D non-Abelian mechanics with a distinct  advantage over 2D systems: arbitrary rotations of the vibrational pseudospin can be achieved with only small modulation of the network elasticity and without appreciable change in the wave-packet momentum. This hidden-symmetry construction is readily extended to quantum systems, where it takes an even simpler form in tight-binding Hamiltonians. 


\end{abstract}

\maketitle

\subparagraph{Introduction}
Symmetry is a fundamental physical principle governing the spectral, topological, and dynamical properties of physical systems~\cite{bradlyn2016beyond,rao2019observation,cai2020symmetry}.
Beyond conventional spatial and non-spatial symmetry descriptions~\cite{dresselhaus2007group,yves2026symmetry}, the underlying Hamiltonians can possess hidden symmetries that are not apparent from the geometry.
Such symmetries offer new opportunities for engineering physical properties, as explored in electronic~\cite{hou2013hidden,hou2017hidden,sayyad2022protection}, photonic, and acoustic systems~\cite{xiong2020hidden,rontgen2023hidden,mu2026spatial,meng2026gauge,
rontgen2021latent,morfonios2021flat,cui2023experimental,zheng2023robust,rontgen2024topological,
danawe2022finite,azizi2023dynamics,park2022topological}.
In mechanics, Maxwell lattices provide a versatile platform for exploring hidden symmetries, as their floppy modes~\cite{maxwell1864calculation,huber2016topological,
kane2014topological,paulose2015topological,baardink2018localizing,
mao2018maxwell,zhou2018topological,zhou2019topological,mcinerney2020hidden,
tang2024fully,zhang20263d} can enable global soft deformations and continuously tunable responses~\cite{sun2012surface,rocklin2017transformable,bertoldi2017flexible}.

A particularly intriguing class of hidden symmetries arises from geometric dualities between distinct mechanical configurations~\cite{fruchart2020dualities,fruchart2023systematic,lei2021self,lei2022duality}.
At a self-dual point, the duality maps the system onto itself, thereby emerging as a hidden symmetry analogous to the Kramers--Wannier duality symmetry~\cite{kramers1941statistics}.
Such symmetry gives rise to Kramers-like degeneracies throughout the vibrational spectrum~\cite{kramers1930theorie} and enables non-Abelian mechanical responses~\cite{fruchart2020dualities,meng2025non}.
Although the mechanism underlying duality-induced hidden symmetry in two-dimensional mechanical networks is known~\cite{lei2022duality,fruchart2023systematic}, the extension of this symmetry to three dimensions remains an open challenge.

Here we extend the duality-based construction of hidden symmetry to three-dimensional mechanical networks. The key geometric ingredient is an isospectral rotation: rotating a network about one of its central-force bonds leaves its vibrational spectrum unchanged. Coupling two configurations related by this operation gives rise to a hidden-symmetric structure. We investigate the consequences of this construction in two complementary systems. In a cubic network, we show how breaking the hidden symmetry without changing spatial symmetries can lift the fourfold degeneracy, reorganizing the Dirac nodal lines into double-helical pairs of Weyl nodal lines accompanied by drumhead surface modes. In the transformable kagome stack, a global soft deformation tunes the system away from self-duality, connecting the Dirac and Weyl regimes. Although the dual configurations have identical spectra, their Weyl points carry opposite topological charges and their surface modes localize on opposite boundaries. We further investigate the non-Abelian dynamics of wave packets, where the availability of distinct momentum-space planes enables noncommuting pseudospin rotations and, consequently, arbitrary pseudospin manipulation with weak modulation of network elasticity and negligible changes in wave-packet momentum. Finally, we demonstrate that this construction is not restricted to mechanical networks by formulating its tight-binding counterpart, with a pair of coupled dual SSH chains providing a minimal example. These results establish a common strategy for engineering hidden symmetries in classical and quantum systems.

\begin{figure*}[!t] 
	\centering
	\resizebox{140mm}{!}{\includegraphics[trim=0.0in 0.0in 0.0in 0.0in]{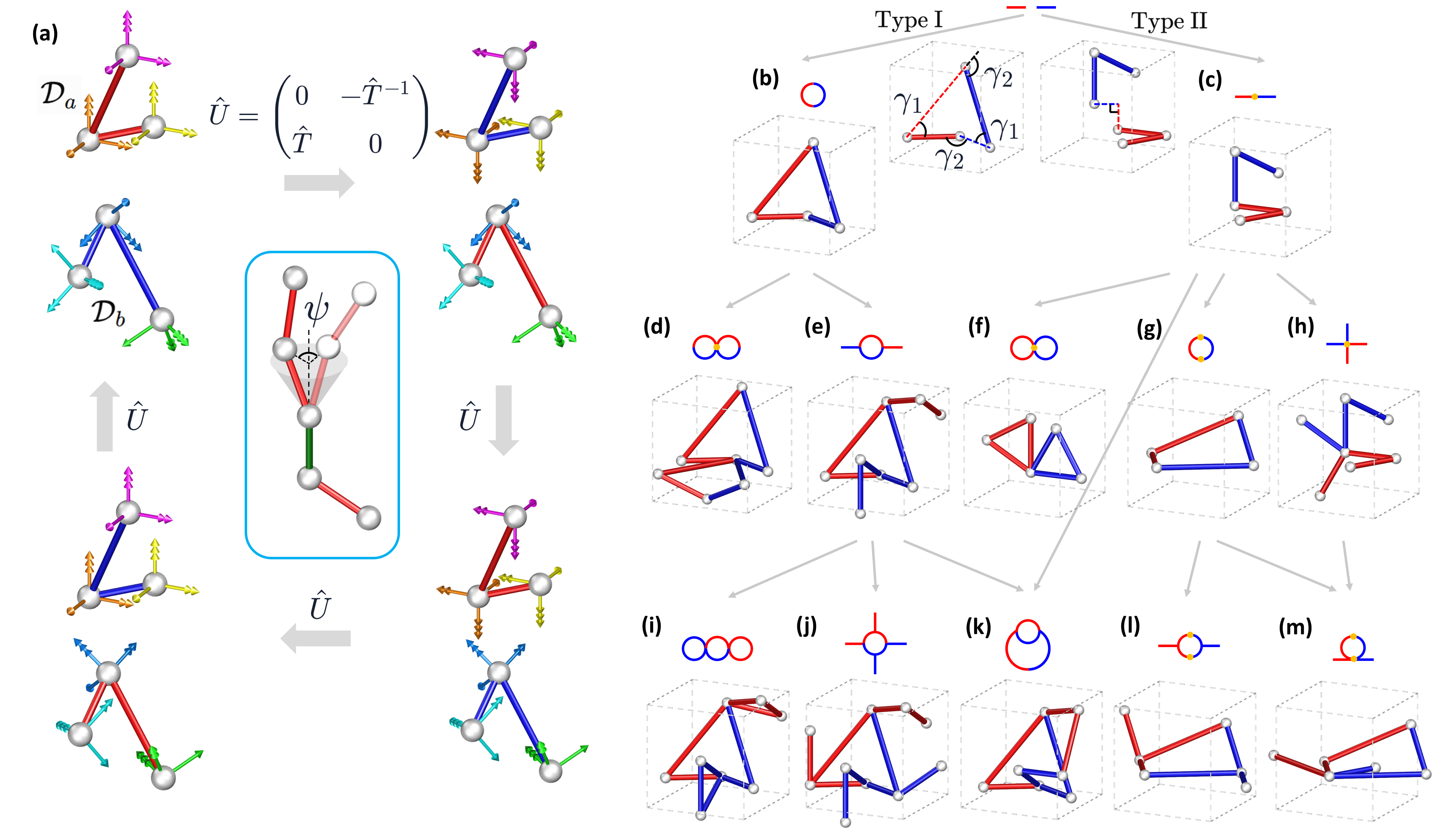} }
	\caption{ (\textbf{a}) Hidden-symmetry operator $\hat U$ constructed from two isospectral networks.
        Inset: Isospectral rotation of a mechanical branch around a central-force bond in three dimensions. {The green bond marks the rotation axis, and the semitransparent geometry shows the rotated configuration.}
        (\textbf{b}--\textbf{m}) Coupling rules and real-space connectivities of structures with hidden symmetry. {Red and blue identify the parts exchanged by the hidden-symmetry operator; yellow marks their common nodes.} The upper diagrams show the local bond relations defining Type I and Type II couplings.
	}\label{fig1}
\end{figure*}

\subparagraph{{Isospectral rotations of mechanical structures}}
{In a central-force spring network, the elastic energy arises from longitudinal spring extensions and compressions}~\cite{mao2018maxwell}:
\begin{equation}
\begin{aligned}
H&=
\frac{1}{2}\sum_{i<j}\lambda_{ij}
\left[
(\mathbf u_i-\mathbf u_j)\cdot \mathbf e_{ij}
\right]^2
=
\frac{1}{2}\mathbf X^\top \mathcal D\mathbf X ,
\end{aligned}
\label{eq:hinge_H}
\end{equation}
where the superscript $\top$ denotes transpose and $\mathbf e_{ij}=
{(\mathbf R_j-\mathbf R_i})/{|\mathbf R_j-\mathbf R_i|}$
is the unit direction from node $i$ to node $j$, and
$\lambda_{ij}$ is the corresponding spring constant.
The vector $\mathbf X=(\mathbf u_1,\ldots,\mathbf u_n)^\top$
collects the vibrational displacements. {Importantly, rotations about central-force bonds [inset of Fig.~\ref{fig1}(a)] generate \emph{isospectral structures}, i.e., distinct networks with identical vibrational spectra. Composing such rotations around multiple bonds induces a local rotation $\hat t_i$ of the displacement at node $i$ (see Supplemental Material~\cite{supmat}). The resulting isospectral transformation for the network $\hat T$ can be written as direct sum over all nodes}
\begin{equation}
\hat T=\bigoplus_{i=1}^{n}\hat t_i,
\label{eq:R_definition}
\end{equation}
which implements the similarity transformation between  the dynamical matrices before ($a$) and after ($b$) the transformation [Fig.~\ref{fig1}(a)], i.e.,
\begin{equation}
\hat T\mathcal D_a\hat T^{-1}=\mathcal D_b,
\label{eq:defination_R}
\end{equation}

\begin{figure*}[!t] 
	\centering
	\resizebox{150mm}{!}{ \includegraphics[width=\textwidth]{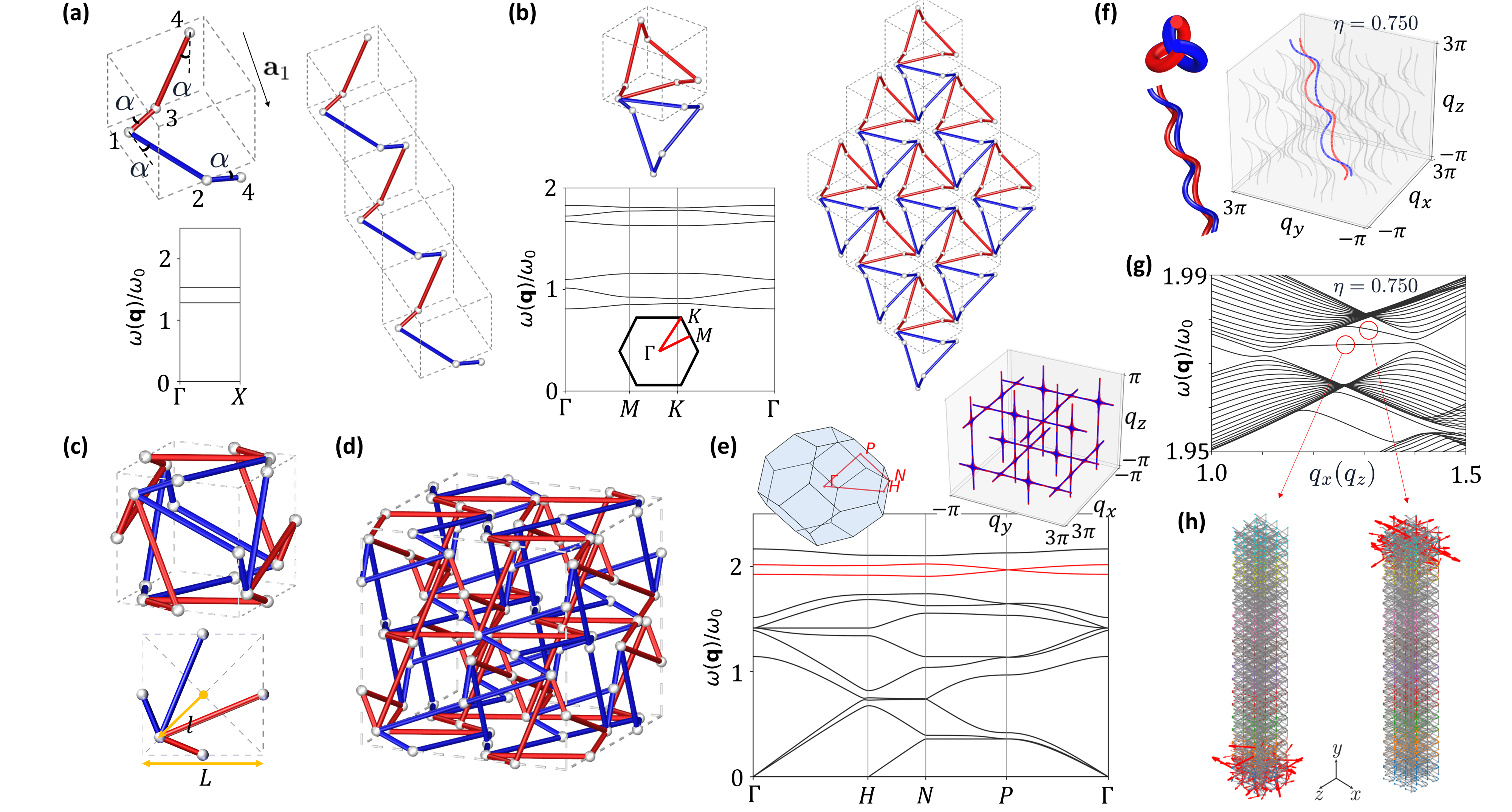}}
	\caption{
       (\textbf{a}) {A 3D helical chain, its band structure, and the Bloch phase across the unit-cell boundary.}
        (\textbf{b}) {A 3D twisted-kagome network and its band structure;} the inset shows the Brillouin-zone path.
        (\textbf{c},\textbf{d}) Unit cell and periodic realization of the FCC network.
        (\textbf{e}) Bulk bands at $\eta=1/\sqrt{2}$; the insets show the Brillouin-zone path and the complete fourfold Dirac lines. The crossing doublets are shown in red.
        (\textbf{f}) Double-helical Weyl-line pairs obtained by breaking hidden symmetry. One pair is highlighted in red and blue, and the others are shown in gray.
        (\textbf{g}) Surface spectrum along $q_x=q_z$ for a slab 20 unit cells thick along the open $y$ direction and periodic in the other two directions. The circles mark two surface modes.
        (\textbf{h}) Displacement fields of the marked modes over a $3\times3$ in-plane repetition, illustrating localization at opposite surfaces.
	}\label{fig2}
\end{figure*}

\begin{figure*}[!t] 
	\centering
	\resizebox{160mm}{!}{\includegraphics[width=\textwidth]{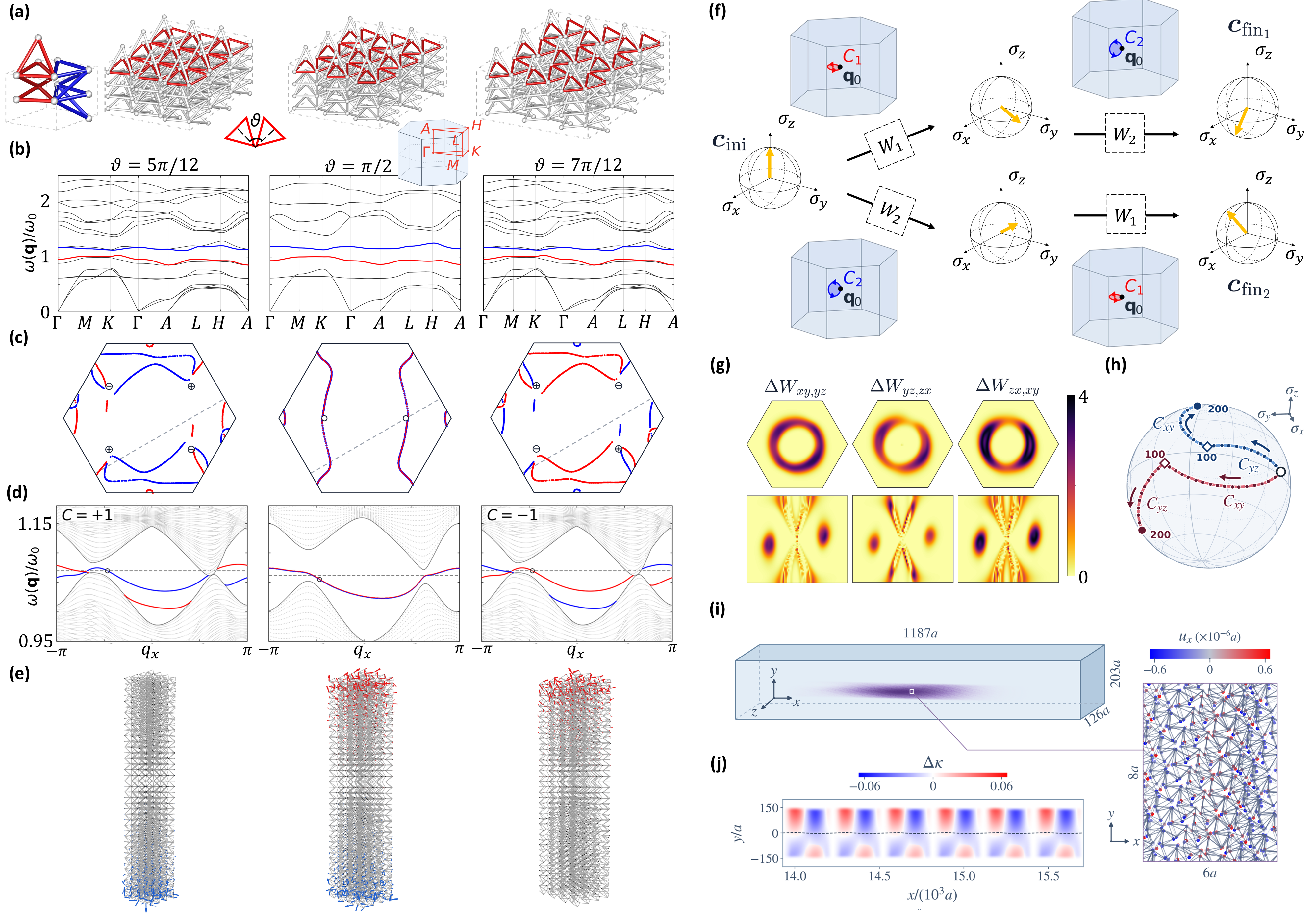} }
	\caption{
        Topological evolution under a global soft deformation and 3D non-Abelian spintronics.
        (\textbf{a}) Different configuration under three opening angles $\vartheta$. The middle configuration $\vartheta=\pi/2$ is self-dual; the other two form a dual pair.
        (\textbf{b}) Bulk bands, with the red and blue doublets meeting at an isolated fourfold Dirac point at self-duality.
        (\textbf{c}) Isofrequency contours showing the Dirac point and its splitting into Weyl points. Signs indicate topological charges; surface arcs connect the projected Weyl points. Gray dashed lines indicate the cuts in (\textbf{d}).
        (\textbf{d}) Surface spectra of slabs 20 unit cells thick. Horizontal dashed lines mark the frequencies in (\textbf{c}), and circles select the modes in (\textbf{e}).
        (\textbf{e}) Displacement fields of the selected modes. Red and blue in (\textbf{c})--(\textbf{e}) denote localization at the upper and lower surfaces, respectively.
        (\textbf{f}) Traversing $C_1$ and $C_2$ in opposite orders produces different final vibrational states.
        (\textbf{g}) Noncommutativity $\Delta W_{ij,kl}$ of the three loop pairs on horizontal and vertical cross sections of the Brillouin zone.
        (\textbf{h}) Bloch-sphere trajectories for $C_{xy}\to C_{yz}$ (red) and $C_{yz}\to C_{xy}$ (blue). Solid curves show semiclassical predictions and dots show molecular dynamics results.
        (\textbf{i}) Wave-packet snapshot. Purple shading shows the amplitude envelope. The inset shows the nodal displacement $u_x$ near the packet center.
        (\textbf{j}) Spatial stiffness modulation for the $C_{xy}$ loop. Color shows the stiffness change $\Delta\kappa$, and the dashed line marks the reference trajectory. 
	}\label{fig3}
\end{figure*}

\subparagraph{Hidden symmetry of two uncoupled dual networks}
{Isospectrality provides a route to constructing hidden symmetry. Consider two uncoupled mechanical networks $a$ and $b$ related by the isospectral transformation $\hat T$ [Eq.~\eqref{eq:defination_R}]. Their combined dynamical matrix is block diagonal,}
\begin{equation}
\mathcal  D_{0} =
\begin{pmatrix}
\mathcal  D_{a} & 0 \\
0 &   \mathcal  D_{b}
\end{pmatrix}.
\label{eq:D0_definition}
\end{equation}
{Combining this transformation with network exchange yields the hidden-symmetry operator}
\begin{equation}
\hat U
=
\begin{pmatrix}
0&-\hat T^{-1}\\
\hat T&0
\end{pmatrix},
\end{equation}
which satisfies $\hat U\mathcal D_0\hat U^{-1}= \mathcal D_0.$
Since $\hat U^2=-I$, every eigenmode has an
orthogonal partner at the same eigenfrequency (see SM~\cite{supmat}).

\subparagraph{Hidden-symmetry-preserving coupling of dual networks}
{To couple the two networks without breaking hidden symmetry, we pair a spring joining node $i^a$ to $j^b$ with one joining $i^b$ to $j^a$, with respective bond directions $\mathbf e_{i^a j^b}$ and $\mathbf e_{i^b j^a}$. As derived in the End Matter, symmetry-preserving bond pairs must satisfy}
\begin{equation}
\mathbf e_{i^a j^b}\mathbf e_{i^a j^b}^\top
=
-\hat t_i^\top
\left(\mathbf e_{i^b j^a}\mathbf e_{i^b j^a}^\top\right)
\hat t_j^\top,
\label{eq:coupling_matrix_condition}
\end{equation}
where $\mathbf e_{i^a j^b}\mathbf e_{i^a j^b}^\top$ is a dyad. For $i\neq j$, this condition requires equal corresponding bond angles and local dihedral angles introduced by the coupling [Fig.~\ref{fig1}(b)].

For $i=j$, the two coupling bonds constrain the same two nodes along different directions. Equation~\eqref{eq:coupling_matrix_condition} requires $\hat t_i=\hat t_j=-\hat t_i^\top$ on the plane of the coupling directions. The rotation angle must therefore be $\pi/2$, with $\mathbf e_{i^b j^a}$ and $\mathbf e_{i^a j^b}$ lying in the plane perpendicular to the rotation axis [Fig.~\ref{fig1}(c)],


The full dynamical matrix $\mathcal D=\mathcal D_0+\mathcal D_c$ then satisfies
\begin{equation}
\hat U\mathcal D\hat U^{-1}=\mathcal D.
\label{eq:full_hidden_sym}
\end{equation}
In the limit of infinitely stiff constraints, the corresponding nodes merge. When Type II coupling ($i=j$) involves node merging, $\hat U^2=-I$ is no longer necessary for hidden symmetry. The two coupling rules yield nonperiodic networks with different real-space connectivities [Fig.~\ref{fig1}(b)--(m)]. In all these networks, the vibrational modes form degenerate pairs. The SM~\cite{supmat} gives the corresponding bond geometries and eigenfrequencies. This algebraic construction holds in any spatial dimension and includes the known 2D hinge symmetry as a special case~\cite{lei2022duality}.

It should be emphasized that this construction can also be extended to quantum tight-binding models, where the coupling conditions are simpler (see End Matter).

\subparagraph{Periodic 3D structures with hidden symmetry}
The same construction readily applies to periodic networks. Figure~\ref{fig2}(a) shows the simplest 3D mechanical helical chain with hidden symmetry. Joining periodic copies of the chain yields a 3D twisted-kagome network with threefold rotational symmetry [Fig.~\ref{fig2}(b)]. Stacking these networks and their inversion-related images produces a mechanical network with face-centered cubic translations and $D_{3d}$ point symmetry (the FCC network) [Fig.~\ref{fig2}(c)]. The accompanying band structures exhibit twofold degeneracy  at each Bloch momentum. The SM~\cite{supmat} provides the explicit hidden-symmetry operators for all three structures.

Figure~\ref{fig2}(c) defines the FCC unit cell and its geometric parameter $\eta=2l/L$. At $\eta=1/\sqrt{2}$, hidden symmetry emerges [Fig.~\ref{fig2}(e)], and crossings between doublets form perpendicular fourfold Dirac lines [inset of Fig.~\ref{fig2}(e)]~\cite{ji2023unconventional}. Varying $\eta$ away from $1/\sqrt{2}$ breaks hidden symmetry while preserving $D_{3d}$ spatial symmetries. The global twofold degeneracy is lifted, and each Dirac line splits into two twofold-degenerate Weyl lines forming a double helix [Fig.~\ref{fig2}(f)]~\cite{zhang2019phononic,chen2017topological,sun2017double}. These Weyl lines are accompanied by \emph{drumhead surface states}~\cite{stenull2016topological,xiong2018topological,deng2019nodal,
ma2024observation}.
At fixed surface momentum $(q_x,q_z)$, varying $q_y$ traces a closed one-dimensional path through the bulk Brillouin zone. Its Berry phase changes by $\pi$ as the surface momentum crosses the projection of a Weyl line, accounting for drumhead states in the projected bulk gap~\cite{chan20163}.
Figure~\ref{fig2}(g) shows these in-gap surface modes, with the two marked modes localized at opposite boundaries [Fig.~\ref{fig2}(h)]. Hidden symmetry thus provides a means of controlling band degeneracies and topology without changing spatial symmetry.

\subparagraph{Duality and topological evolution along a global soft deformation}
Our construction also yields a network of planar twisted kagome layers joined by diagonal interlayer springs (the stacked kagome). This transformable 3D superisostatic lattice~\cite{stenull2019signatures} exhibits hidden symmetry and supports continuous global soft deformation through Guest-Hutchinson modes [Fig.~\ref{fig3}(a)]~\cite{rocklin2017transformable,bertoldi2017flexible}.
At fixed reduced momentum $\mathbf q$, configurations with opening angles $\vartheta$ and $\pi-\vartheta$ form a dual pair and obey
\begin{equation}
\mathcal D(\vartheta,\mathbf q)
=
\mathcal U(\mathbf q)
\mathcal D(\pi-\vartheta,\mathbf q)
\mathcal U(\mathbf q)^{-1},
\label{eq:duality}
\end{equation}
where $\mathcal U(\mathbf q)=U(\mathbf q)\mathcal K$ with $\mathcal K$ denotes complex conjugation. Dual configurations have identical bulk band structures, as illustrated for $\vartheta=5\pi/12$ and $7\pi/12$ in Fig.~\ref{fig3}(b). The Brillouin zone contains two pairs of Weyl points, with opposite chiralities within each pair [Fig.~\ref{fig3}(c)]. Surface arcs connecting each pair correspond to topologically protected surface states [Fig.~\ref{fig3}(c)]~\cite{wan2011topological,li2018weyl,shi2019elastic}. Corresponding Weyl points in the dual configurations also have opposite chiralities, and their surface states are localized on opposite boundaries [Fig.~\ref{fig3}(e)].

At self-duality ($\vartheta=\pi/2$), hidden symmetry emerges and all bands form doublets [Fig.~\ref{fig3}(b)]. Two Weyl points of opposite chirality merge into a fourfold Dirac point [Fig.~\ref{fig3}(c)]~\cite{cai2020symmetry,xie2020dirac}. Time-reversal symmetry produces a second fourfold Dirac point at the opposite momentum. The merging of Weyl points thus marks a transition from a Weyl to a Dirac semimetal~\cite{xie2020dirac}. The Weyl arcs also merge into twofold-degenerate Dirac arcs [Figs.~\ref{fig3}(c) and \ref{fig3}(d)]~\cite{kargarian2016surface,kargarian2018deformation}. Duality maps each topological surface mode to the opposite boundary, so the Dirac arcs are accompanied by dual surface modes on opposite boundaries.

\subparagraph{3D non-Abelian mechanical spintronics}
An isolated degenerate doublet allows a wave packet to occupy
a coherent mixture of two vibrational modes. Their relative amplitudes and phase define an internal pseudospin-$1/2$ state on a Bloch sphere~\cite{fruchart2020dualities}. If
a wave packet undergoes parallel transport between two momenta along different paths, it generally produces distinct final states, which generally cannot be removed by a single global phase. Transport along a closed loop $C_i$ yields a non-Abelian Berry holonomy, or Wilson loop $W[C_i]$~\cite{wilczek1984appearance, sugawa2021wilson}. Traversing two loops $C_1$ and $C_2$ in opposite orders around the same momentum [Fig.~\ref{fig3}(f)] can therefore produce different final superpositions,
\begin{equation}
W[C_{1}]W[C_{2}]\boldsymbol c_{\mathrm{ini}} \neq W[C_{2}]W[C_{1}] \boldsymbol c_{\mathrm{ini}}.
\end{equation}
This path dependence arises from the noncommutativity of the non-Abelian Berry connection~\cite{supmat}.

We demonstrate this non-Abelian transport in the 3D self-dual stacked kagome network. Unlike in the 2D system, small local loops in different planes of the 3D system rotate the internal state on the Bloch sphere about different axes. Thus, by tuning the loop areas and traversal counts, one can reach any superposition of the two degenerate modes. We quantify the noncommutativity of each loop pair by
\begin{equation}
\Delta W_{ij,kl}=
\left|\operatorname{Tr}\left(
W_{ij}W_{kl}W_{ij}^{-1}W_{kl}^{-1}-I
\right)\right|,
\label{eq:Wilson_group_commutator}
\end{equation}
where $W_{ij}=W[C_{ij}]^{100}$ for a local loop $C_{ij}$ in the $q_i q_j$ plane, with $(ij),(kl)\in\{(xy),(yz),(zx)\}$. Repeating each loop 100 times enhances the contrast while keeping the operation local in momentum space~\cite{lv2023measurement}. Fig.~\ref{fig3}(g) maps $\Delta W_{ij,kl}$ on two momentum-space faces, which reveals pronounced noncommutativity. 

A key advantage of this 3D system over its 2D counterpart is that non-Abelian operations do not require Wilson loops spanning the Brillouin zone~\cite{fruchart2020dualities}. To give a realistic demonstration,  we perform molecular dynamic simulation of two wave packets initialized with the same pseudospin traverse $C_{xy}$ and $C_{yz}$ 100 times each in opposite orders. We find they end up at the distinct final states on Bloch sphere and the trajectories match well with prediction of a semiclassical theory (final angular deviations below $0.4\%$, see Fig.~\ref{fig3}(h) and SM~\cite{supmat}). In implementation, we find a small elastic variation about $12\%$ from its uniform value along the reference trajectories is sufficient to steer the wave-packet momentum along the intended path [Fig.~\ref{fig3}(j)].  More importantly, we find these non-Abelian operations leave the propagation direction and speed of the wave-packet center nearly unchanged [Fig.~\ref{fig3}(i)], which facilitates phononic circuits with non-Abelian logic gates~\cite{chen2022classical,chen2024transient,lu2025experimental}.

\subparagraph{Discussion and Conclusion}
In summary, we establish a method for constructing hidden symmetry in 3D mechanical networks by coupling dual isospectral configurations. Our designed networks use hidden symmetry to reshape topological bands and realize non-Abelian mechanical spintronics, enabling arbitrary pseudospin control through small local changes in wave-packet momentum. This allows information to be encoded in the vibrational state of the wave packet and may ultimately enable non-Abelian computation in mechanical systems~\cite{zanardi1999holonomic}.  Moreover, the tight-binding example in the End Matter extends this construction to quantum systems, illustrating its broader applicability and providing a route toward quantum implementations.

\begin{acknowledgments} 
	\subparagraph{Acknowledgments:} The authors are grateful to D. Zhou, W. Chen for careful reading of manuscript. This work is supported by  the National Natural Science Foundation of China (No.~12275127, 12347102),  the Natural Science Foundation of Jiangsu Province (No. BK20250058, No. BK20233001), the Fundamental and Interdisciplinary Disciplines Breakthrough Plan of the Ministry of Education of China (No. JYB2025XDXM502), Program for Innovative Talents and Entrepreneur in Jiangsu, the Fundamental Research Funds for the Central Universities (KG202501), the Innovation Program for Quantum Science and Technology (No. 2024ZD0300101).
\end{acknowledgments} 

\bibliography{ref}

@misc{supmat,
  note = {See Supplemental Material for the network geometries,
          symmetry operators, band structures, and simulation details.}
}

@article{davis2022moving,
  title={Moving window techniques to model shock wave propagation using the concurrent atomistic--continuum method},
  author={Davis, Alexander S and Lloyd, Jeffrey T and Agrawal, Vinamra},
  journal={Computer Methods in Applied Mechanics and Engineering},
  volume={389},
  pages={114360},
  year={2022},
  doi={10.1016/j.cma.2021.114360},
  publisher={Elsevier}
}

@article{culcer2005coherent,
  title={Coherent wave-packet evolution in coupled bands},
  author={Culcer, Dimitrie and Yao, Yugui and Niu, Qian},
  journal={Physical Review B},
  volume={72},
  number={8},
  pages={085110},
  year={2005},
  doi={10.1103/PhysRevB.72.085110},
  publisher={APS}
}

@article{swope1982computer,
  title={A computer simulation method for the calculation of equilibrium constants for the formation of physical clusters of molecules: Application to small water clusters},
  author={Swope, William C and Andersen, Hans C and Berens, Peter H and Wilson, Kent R},
  journal={The Journal of chemical physics},
  volume={76},
  number={1},
  pages={637--649},
  year={1982},
  doi={10.1063/1.442716},
  publisher={AIP Publishing}
}

@article{maxwell1864calculation,
  title={L. on the calculation of the equilibrium and stiffness of frames},
  author={Maxwell, J Clerk},
  journal={The London, Edinburgh, and Dublin Philosophical Magazine and Journal of Science},
  volume={27},
  number={182},
  pages={294--299},
  year={1864},
  doi={10.1080/14786446408643668},
  publisher={Taylor \& Francis}
}

@article{kane2014topological,
  title={Topological boundary modes in isostatic lattices},
  author={Kane, Charles L and Lubensky, Tom C},
  journal={Nature Physics},
  volume={10},
  number={1},
  pages={39--45},
  year={2014},
  doi={10.1038/nphys2835},
  publisher={Nature Publishing Group UK London}
}

@article{paulose2015topological,
  title={Topological modes bound to dislocations in mechanical metamaterials},
  author={Paulose, Jayson and Chen, Bryan Gin-ge and Vitelli, Vincenzo},
  journal={Nature Physics},
  volume={11},
  number={2},
  pages={153--156},
  year={2015},
  doi={10.1038/nphys3185},
  publisher={Nature Publishing Group UK London}
}

@article{rocklin2017transformable,
  title={Transformable topological mechanical metamaterials},
  author={Rocklin, D Zeb and Zhou, Shangnan and Sun, Kai and Mao, Xiaoming},
  journal={Nature communications},
  volume={8},
  number={1},
  pages={14201},
  year={2017},
  doi={10.1038/ncomms14201},
  publisher={Nature Publishing Group UK London}
}

@article{mao2018maxwell,
  title={Maxwell lattices and topological mechanics},
  author={Mao, Xiaoming and Lubensky, Tom C},
  journal={Annual Review of Condensed Matter Physics},
  volume={9},
  pages={413--433},
  year={2018},
  doi={10.1146/annurev-conmatphys-033117-054235},
  publisher={Annual Reviews}
}

@article{bertoldi2017flexible,
  title={Flexible mechanical metamaterials},
  author={Bertoldi, Katia and Vitelli, Vincenzo and Christensen, Johan and Van Hecke, Martin},
  journal={Nature Reviews Materials},
  volume={2},
  number={11},
  pages={1--11},
  year={2017},
  doi={10.1038/natrevmats.2017.66},
  publisher={Nature Publishing Group}
}

@article{deng2019nodal,
  title={Nodal rings and drumhead surface states in phononic crystals},
  author={Deng, Weiyin and Lu, Jiuyang and Li, Feng and Huang, Xueqin and Yan, Mou and Ma, Jiahong and Liu, Zhengyou},
  journal={Nature communications},
  volume={10},
  number={1},
  pages={1769},
  year={2019},
  doi={10.1038/s41467-019-09820-8},
  publisher={Nature Publishing Group UK London}
}

@book{dresselhaus2007group,
  title={Group theory: application to the physics of condensed matter},
  author={Dresselhaus, Mildred S and Dresselhaus, Gene and Jorio, Ado},
  year={2007},
  doi={10.1007/978-3-540-32899-5},
  publisher={Springer Science \& Business Media}
}

@article{fruchart2020dualities,
  title={Dualities and non-Abelian mechanics},
  author={Fruchart, Michel and Zhou, Yujie and Vitelli, Vincenzo},
  journal={Nature},
  volume={577},
  number={7792},
  pages={636--640},
  year={2020},
  doi={10.1038/s41586-020-1932-6},
  publisher={Nature Publishing Group UK London}
}

@article{lei2021self,
  title={Self-assembly of isostatic self-dual colloidal crystals},
  author={Lei, Qun-Li and Zheng, Wei and Tang, Feng and Wan, Xiangang and Ni, Ran and Ma, Yu-qiang},
  journal={Physical Review Letters},
  volume={127},
  number={1},
  pages={018001},
  year={2021},
  doi={10.1103/PhysRevLett.127.018001},
  publisher={APS}
}

@article{lei2022duality,
  title={Duality, hidden symmetry, and dynamic isomerism in 2D hinge structures},
  author={Lei, Qun-Li and Tang, Feng and Hu, Ji-Dong and Ma, Yu-qiang and Ni, Ran},
  journal={Physical Review Letters},
  volume={129},
  number={12},
  pages={125501},
  year={2022},
  doi={10.1103/PhysRevLett.129.125501},
  publisher={APS}
}

@article{hou2013hidden,
  title={Hidden-symmetry-protected topological semimetals on a square lattice},
  author={Hou, Jing-Min},
  journal={Physical Review Letters},
  volume={111},
  number={13},
  pages={130403},
  year={2013},
  doi={10.1103/PhysRevLett.111.130403},
  publisher={APS}
}

@article{hou2017hidden,
  title={Hidden symmetry-protected Z 2 topological insulator in a cubic lattice},
  author={Hou, Jing-Min and Chen, Wei},
  journal={Physical Review B},
  volume={96},
  number={23},
  pages={235108},
  year={2017},
  doi={10.1103/PhysRevB.96.235108},
  publisher={APS}
}

@article{kramers1930theorie,
  title={Th{\'e}orie g{\'e}n{\'e}rale de la rotation paramagn{\'e}tique dans les cristaux},
  author={Kramers, Hendrik Antoon},
  journal={Proc. Acad. Amst},
  volume={33},
  number={6},
  year={1930}
}

@article{zhou2019topological,
  title={Topological boundary floppy modes in quasicrystals},
  author={Zhou, Di and Zhang, Leyou and Mao, Xiaoming},
  journal={Physical Review X},
  volume={9},
  number={2},
  pages={021054},
  year={2019},
  doi={10.1103/PhysRevX.9.021054},
  publisher={APS}
}

@article{tang2024fully,
  title={Fully polarized topological isostatic metamaterials in three dimensions},
  author={Tang, Zheng and Ma, Fangyuan and Li, Feng and Yao, Yugui and Zhou, Di},
  journal={Physical Review Letters},
  volume={133},
  number={10},
  pages={106101},
  year={2024},
  doi={10.1103/PhysRevLett.133.106101},
  publisher={APS}
}

@article{danawe2022finite,
  title={Finite-frequency topological maxwell modes in mechanical self-dual kagome lattices},
  author={Danawe, Hrishikesh and Li, Heqiu and Sun, Kai and Tol, Serife},
  journal={Physical Review Letters},
  volume={129},
  number={20},
  pages={204302},
  year={2022},
  doi={10.1103/PhysRevLett.129.204302},
  publisher={APS}
}

@article{wilczek1984appearance,
  title={Appearance of gauge structure in simple dynamical systems},
  author={Wilczek, Frank and Zee, Anthony},
  journal={Physical Review Letters},
  volume={52},
  number={24},
  pages={2111},
  year={1984},
  doi={10.1103/PhysRevLett.52.2111},
  publisher={APS}
}

@article{mu2026spatial,
  title={Spatial Inversion Kramers Degeneracy},
  author={Mu, Jialu and Yang, Biao and Guo, Qinghua},
  journal={Physical Review Letters},
  volume={136},
  number={13},
  pages={136601},
  year={2026},
  doi={10.1103/PhysRevLett.136.136601},
  publisher={APS}
}

@article{meng2026gauge,
  title={Gauge-field-induced duality group in metamaterials},
  author={Meng, Yan and Zou, Hong-yu and Zheng, Naifu and Yang, Linyun and Zhang, Ruo-Yang and Chen, Jingming and Xi, Xiang and Yan, Bei and Ge, Yong and Guan, Yi-jun and others},
  journal={Nature Communications},
  volume={17},
  pages={6520},
  year={2026},
  doi={10.1038/s41467-026-73117-w},
  publisher={Nature Publishing Group UK London}
}

@article{yves2026symmetry,
  title={Symmetry-driven artificial phononic media},
  author={Yves, Simon and Fruchart, Michel and Fleury, Romain and Shmuel, Gal and Vitelli, Vincenzo and Haberman, Michael R and Al{\`u}, Andrea},
  journal={Nature Reviews Materials},
  volume={11},
  number={2},
  pages={156--180},
  year={2026},
  doi={10.1038/s41578-025-00860-9},
  publisher={Nature Publishing Group UK London}
}

@article{fruchart2023systematic,
  title={Systematic generation of Hamiltonian families with dualities},
  author={Fruchart, Michel and Yao, Claudia and Vitelli, Vincenzo},
  journal={Physical Review Research},
  volume={5},
  number={2},
  pages={023099},
  year={2023},
  doi={10.1103/PhysRevResearch.5.023099},
  publisher={APS}
}

@article{rontgen2021latent,
  title={Latent symmetry induced degeneracies},
  author={R{\"o}ntgen, M and Pyzh, M and Morfonios, CV and Palaiodimopoulos, NE and Diakonos, FK and Schmelcher, P},
  journal={Physical Review Letters},
  volume={126},
  number={18},
  pages={180601},
  year={2021},
  doi={10.1103/PhysRevLett.126.180601},
  publisher={APS}
}

@article{sayyad2022protection,
  title={Protection of all nondefective twofold degeneracies by antiunitary symmetries in non-Hermitian systems},
  author={Sayyad, Sharareh},
  journal={Physical Review Research},
  volume={4},
  number={4},
  pages={043213},
  year={2022},
  doi={10.1103/PhysRevResearch.4.043213},
  publisher={APS}
}

@article{morfonios2021flat,
  title={Flat bands by latent symmetry},
  author={Morfonios, CV and R{\"o}ntgen, M and Pyzh, M and Schmelcher, P},
  journal={Physical Review B},
  volume={104},
  number={3},
  pages={035105},
  year={2021},
  doi={10.1103/PhysRevB.104.035105},
  publisher={APS}
}

@article{rontgen2024topological,
  title={Topological states protected by hidden symmetry},
  author={R{\"o}ntgen, Malte and Chen, Xuelong and Gao, Wenlong and Pyzh, Maxim and Schmelcher, Peter and Pagneux, Vincent and Achilleos, Vassos and Coutant, Antonin},
  journal={Physical Review B},
  volume={110},
  number={3},
  pages={035106},
  year={2024},
  doi={10.1103/PhysRevB.110.035106},
  publisher={APS}
}

@article{xiong2020hidden,
  title={Hidden-symmetry-enforced nexus points of nodal lines in layer-stacked dielectric photonic crystals},
  author={Xiong, Zhongfei and Zhang, Ruo-Yang and Yu, Rui and Chan, Che Ting and Chen, Yuntian},
  journal={Light: Science \& Applications},
  volume={9},
  number={1},
  pages={176},
  year={2020},
  doi={10.1038/s41377-020-00382-9},
  publisher={Nature Publishing Group UK London}
}

@article{rontgen2023hidden,
  title={Hidden symmetries in acoustic wave systems},
  author={R{\"o}ntgen, Malte and Morfonios, Christian V and Schmelcher, Peter and Pagneux, Vincent},
  journal={Physical Review Letters},
  volume={130},
  number={7},
  pages={077201},
  year={2023},
  doi={10.1103/PhysRevLett.130.077201},
  publisher={APS}
}

@article{meng2025non,
  title={Non-Abelian characteristics of elastic waves in dual mechanical metamaterials},
  author={Meng, Fan-Shu and Wang, Yi-Ze},
  journal={Physical Review B},
  volume={111},
  number={22},
  pages={224112},
  year={2025},
  doi={10.1103/4zry-dp3g},
  publisher={APS}
}

@article{azizi2023dynamics,
  title={Dynamics of self-dual kagome metamaterials and the emergence of fragile topology},
  author={Azizi, Pegah and Sarkar, Siddhartha and Sun, Kai and Gonella, Stefano},
  journal={Physical review letters},
  volume={130},
  number={15},
  pages={156101},
  year={2023},
  doi={10.1103/PhysRevLett.130.156101},
  publisher={APS}
}

@article{cui2023experimental,
  title={Experimental realization of stable exceptional chains protected by non-Hermitian latent symmetries unique to mechanical systems},
  author={Cui, Xiaohan and Zhang, Ruo-Yang and Wang, Xulong and Wang, Wei and Ma, Guancong and Chan, CT},
  journal={Physical Review Letters},
  volume={131},
  number={23},
  pages={237201},
  year={2023},
  doi={10.1103/PhysRevLett.131.237201},
  publisher={APS}
}

@article{zheng2023robust,
  title={Robust topological edge states induced by latent mirror symmetry},
  author={Zheng, Li-Yang and Li, Yu-Fan and Zhang, Jin and Huang, Yongsheng},
  journal={Physical Review B},
  volume={108},
  number={22},
  pages={L220303},
  year={2023},
  doi={10.1103/PhysRevB.108.L220303},
  publisher={APS}
}

@article{huber2016topological,
  title={Topological mechanics},
  author={Huber, Sebastian D},
  journal={Nature Physics},
  volume={12},
  number={7},
  pages={621--623},
  year={2016},
  doi={10.1038/nphys3801},
  publisher={Nature Publishing Group UK London}
}

@article{ma2024observation,
  title={Observation of higher-order nodal-line semimetal in phononic crystals},
  author={Ma, Qiyun and Pu, Zhenhang and Ye, Liping and Lu, Jiuyang and Huang, Xueqin and Ke, Manzhu and He, Hailong and Deng, Weiyin and Liu, Zhengyou},
  journal={Physical Review Letters},
  volume={132},
  number={6},
  pages={066601},
  year={2024},
  doi={10.1103/PhysRevLett.132.066601},
  publisher={APS}
}

@article{zhang2019phononic,
  title={Phononic helical nodal lines with PT protection in MoB 2},
  author={Zhang, TT and Miao, H and Wang, Q and Lin, JQ and Cao, Y and Fabbris, G and Said, AH and Liu, X and Lei, HC and Fang, Z and others},
  journal={Physical Review Letters},
  volume={123},
  number={24},
  pages={245302},
  year={2019},
  doi={10.1103/PhysRevLett.123.245302},
  publisher={APS}
}

@article{sugawa2021wilson,
  title={Wilson loop and Wilczek-Zee phase from a non-Abelian gauge field},
  author={Sugawa, Seiji and Salces-Carcoba, Francisco and Yue, Yuchen and Putra, Andika and Spielman, IB},
  journal={npj Quantum Information},
  volume={7},
  number={1},
  pages={144},
  year={2021},
  doi={10.1038/s41534-021-00483-2},
  publisher={Nature Publishing Group UK London}
}

@article{lv2023measurement,
  title={Measurement of non-Abelian gauge fields using multiloop amplification},
  author={Lv, Qing-Xian and Liu, Hong-Zhi and Du, Yan-Xiong and Chen, Lin-Qing and Wang, Meng and Liang, Jia-Hao and Fu, Zhao-Xin and Chen, Zi-Yuan and Yan, Hui and Zhu, Shi-Liang},
  journal={Physical Review A},
  volume={108},
  number={2},
  pages={023316},
  year={2023},
  doi={10.1103/PhysRevA.108.023316},
  publisher={APS}
}

@article{wan2011topological,
  title={Topological semimetal and Fermi-arc surface states in the electronic structure of pyrochlore iridates},
  author={Wan, Xiangang and Turner, Ari M and Vishwanath, Ashvin and Savrasov, Sergey Y},
  journal={Physical Review B—Condensed Matter and Materials Physics},
  volume={83},
  number={20},
  pages={205101},
  year={2011},
  doi={10.1103/PhysRevB.83.205101},
  publisher={APS}
}

@article{stenull2016topological,
  title={Topological phonons and Weyl lines in three dimensions},
  author={Stenull, Olaf and Kane, CL and Lubensky, TC},
  journal={Physical review letters},
  volume={117},
  number={6},
  pages={068001},
  year={2016},
  doi={10.1103/PhysRevLett.117.068001},
  publisher={APS}
}

@article{stenull2019signatures,
  title={Signatures of topological phonons in superisostatic lattices},
  author={Stenull, Olaf and Lubensky, TC},
  journal={Physical review letters},
  volume={122},
  number={24},
  pages={248002},
  year={2019},
  doi={10.1103/PhysRevLett.122.248002},
  publisher={APS}
}

@article{chen2017topological,
  title={Topological semimetals with a double-helix nodal link},
  author={Chen, Wei and Lu, Hai-Zhou and Hou, Jing-Min},
  journal={Physical Review B},
  volume={96},
  number={4},
  pages={041102},
  year={2017},
  doi={10.1103/PhysRevB.96.041102},
  publisher={APS}
}

@article{sun2017double,
  title={Double helix nodal line superconductor},
  author={Sun, Xiao-Qi and Lian, Biao and Zhang, Shou-Cheng},
  journal={Physical review letters},
  volume={119},
  number={14},
  pages={147001},
  year={2017},
  doi={10.1103/PhysRevLett.119.147001},
  publisher={APS}
}

@article{park2022topological,
  title={Topological phase transitions of non-Abelian charged nodal lines in spring-mass systems},
  author={Park, Haedong and Wong, Stephan and Bouhon, Adrien and Slager, Robert-Jan and Oh, Sang Soon},
  journal={Physical Review B},
  volume={105},
  number={21},
  pages={214108},
  year={2022},
  doi={10.1103/PhysRevB.105.214108},
  publisher={APS}
}

@article{kargarian2016surface,
  title={Are the surface Fermi arcs in Dirac semimetals topologically protected?},
  author={Kargarian, Mehdi and Randeria, Mohit and Lu, Yuan-Ming},
  journal={Proceedings of the National Academy of Sciences},
  volume={113},
  number={31},
  pages={8648--8652},
  year={2016},
  doi= {10.1073/pnas.1524787113},
  publisher={National Academy of Sciences}
}

@article{osterloh2005cold,
  title={Cold atoms in non-abelian gauge potentials: From the hofstadter" moth" to lattice gauge theory},
  author={Osterloh, K and Baig, M and Santos, Luis and Zoller, P and Lewenstein, Maciej},
  journal={Physical review letters},
  volume={95},
  number={1},
  pages={010403},
  year={2005},
  doi={10.1103/PhysRevLett.95.010403},
  publisher={APS}
}

@article{ji2023unconventional,
  title={Unconventional surface responses of fourfold-degenerate Dirac-nodal-line semimetals in sonic crystals},
  author={Ji, Chang-Yin and Tang, Jijie and Li, Xiao-Ping and Tang, Zheng and Zhou, Di and Wang, Yeliang and Li, Feng and Li, Jiafang and Yao, Yugui},
  journal={Physical Review Applied},
  volume={20},
  number={6},
  pages={064047},
  year={2023},
  doi={10.1103/PhysRevApplied.20.064047},
  publisher={APS}
}

@article{xiong2018topological,
  title={Topological node lines in mechanical metacrystals},
  author={Xiong, Zhan and Wang, Hai-Xiao and Ge, Hao and Shi, Jinjie and Luo, Jie and Lai, Yun and Lu, Ming-Hui and Jiang, Jian-Hua},
  journal={Physical Review B},
  volume={97},
  number={18},
  pages={180101},
  year={2018},
  doi={10.1103/PhysRevB.97.180101},
  publisher={APS}
}

@article{cai2020symmetry,
  title={Symmetry-enforced three-dimensional Dirac phononic crystals},
  author={Cai, Xiangxi and Ye, Liping and Qiu, Chunyin and Xiao, Meng and Yu, Rui and Ke, Manzhu and Liu, Zhengyou},
  journal={Light: Science \& Applications},
  volume={9},
  number={1},
  pages={38},
  year={2020},
  doi={10.1038/s41377-020-0273-4},
  publisher={Nature Publishing Group UK London}
}

@article{xie2020dirac,
  title={Dirac points and the transition towards Weyl points in three-dimensional sonic crystals},
  author={Xie, Boyang and Liu, Hui and Cheng, Hua and Liu, Zhengyou and Tian, Jianguo and Chen, Shuqi},
  journal={Light: Science \& Applications},
  volume={9},
  number={1},
  pages={201},
  year={2020},
  doi={10.1038/s41377-020-00416-2},
  publisher={Nature Publishing Group UK London}
}

@article{li2018weyl,
  title={Weyl points and Fermi arcs in a chiral phononic crystal},
  author={Li, Feng and Huang, Xueqin and Lu, Jiuyang and Ma, Jiahong and Liu, Zhengyou},
  journal={Nature Physics},
  volume={14},
  number={1},
  pages={30--34},
  year={2018},
  doi={10.1038/nphys4275},
  publisher={Nature Publishing Group UK London}
}

@article{shi2019elastic,
  title={Elastic Weyl points and surface arc states in three-dimensional structures},
  author={Shi, Xiaotian and Chaunsali, Rajesh and Li, Feng and Yang, Jinkyu},
  journal={Physical Review Applied},
  volume={12},
  number={2},
  pages={024058},
  year={2019},
  doi={10.1103/PhysRevApplied.12.024058},
  publisher={APS}
}

@article{goldman2013realizing,
  title={Realizing non-Abelian gauge potentials in optical square lattices: an application to atomic Chern insulators},
  author={Goldman, Nathan and Gerbier, Fabrice and Lewenstein, M},
  journal={Journal of Physics B: Atomic, Molecular and Optical Physics},
  volume={46},
  number={13},
  pages={134010},
  year={2013},
  doi={10.1088/0953-4075/46/13/134010},
  publisher={IOP Publishing}
}

@article{kargarian2018deformation,
  title={Deformation and stability of surface states in Dirac semimetals},
  author={Kargarian, Mehdi and Lu, Yuan-Ming and Randeria, Mohit},
  journal={Physical Review B},
  volume={97},
  number={16},
  pages={165129},
  year={2018},
  doi={10.1103/PhysRevB.97.165129},
  publisher={APS}
}

@article{chan20163,
  title={Ca 3 P 2 and other topological semimetals with line nodes and drumhead surface states},
  author={Chan, Y-H and Chiu, Ching-Kai and Chou, MY and Schnyder, Andreas P},
  journal={Physical Review B},
  volume={93},
  number={20},
  pages={205132},
  year={2016},
  doi={10.1103/PhysRevB.93.205132},
  publisher={APS}
}

@article{sun2012surface,
  title={Surface phonons, elastic response, and conformal invariance in twisted kagome lattices},
  author={Sun, Kai and Souslov, Anton and Mao, Xiaoming and Lubensky, Tom C},
  journal={Proceedings of the National Academy of Sciences},
  volume={109},
  number={31},
  pages={12369--12374},
  year={2012},
  doi={10.1073/pnas.1119941109},
  publisher={National Academy of Sciences}
}

@article{mcinerney2020hidden,
  title={Hidden symmetries generate rigid folding mechanisms in periodic origami},
  author={McInerney, James and Chen, Bryan Gin-ge and Theran, Louis and Santangelo, Christian D and Rocklin, D Zeb},
  journal={Proceedings of the National Academy of Sciences},
  volume={117},
  number={48},
  pages={30252--30259},
  year={2020},
  doi={10.1073/pnas.2005089117},
  publisher={National Academy of Sciences}
}

@article{chen2024transient,
  title={Transient logic operations in acoustics through dynamic modulation},
  author={Chen, Zhao-xian and Ma, Ling-ling and Ge, Shi-jun and Chen, Ze-Guo and Lu, Ming-hui and Chen, Yan-feng and Lu, Yan-qing},
  journal={Physical Review Applied},
  volume={21},
  number={1},
  pages={L011001},
  year={2024},
  doi={10.1103/PhysRevApplied.21.L011001},
  publisher={APS}
}

@article{zanardi1999holonomic,
  title={Holonomic quantum computation},
  author={Zanardi, Paolo and Rasetti, Mario},
  journal={Physics Letters A},
  volume={264},
  number={2-3},
  pages={94--99},
  year={1999},
  doi={10.1016/S0375-9601(99)00803-8},
  publisher={Elsevier}
}

@article{baardink2018localizing,
  title={Localizing softness and stress along loops in 3D topological metamaterials},
  author={Baardink, Guido and Souslov, Anton and Paulose, Jayson and Vitelli, Vincenzo},
  journal={Proceedings of the National Academy of Sciences},
  volume={115},
  number={3},
  pages={489--494},
  year={2018},
  doi={10.1073/pnas.1713826115},
  publisher={National Academy of Sciences}
}

@article{zhang20263d,
  title={3D topologically polarized elastic metamaterials enable asymmetric energy isolation at finite frequencies},
  author={Zhang, Shaoyuan and Gong, Xuejian and Ma, Fangyuan and Tang, Zheng and Wu, Ying and Zhou, Di and Li, Feng and Yao, Yugui},
  journal={Science Advances},
  volume={12},
  number={29},
  pages={eaec6144},
  year={2026},
  doi={10.1126/sciadv.aec6144},
  publisher={American Association for the Advancement of Science}
}

@article{zhou2018topological,
  title={Topological edge floppy modes in disordered fiber networks},
  author={Zhou, Di and Zhang, Leyou and Mao, Xiaoming},
  journal={Physical review letters},
  volume={120},
  number={6},
  pages={068003},
  year={2018},
  doi={10.1103/PhysRevLett.120.068003},
  publisher={APS}
}

@article{bradlyn2016beyond,
  title={Beyond Dirac and Weyl fermions: Unconventional quasiparticles in conventional crystals},
  author={Bradlyn, Barry and Cano, Jennifer and Wang, Zhijun and Vergniory, MG and Felser, C and Cava, Robert Joseph and Bernevig, B Andrei},
  journal={Science},
  volume={353},
  number={6299},
  pages={aaf5037},
  year={2016},
  doi={10.1126/science.aaf5037},
  publisher={American Association for the Advancement of Science}
}

@article{rao2019observation,
  title={Observation of unconventional chiral fermions with long Fermi arcs in CoSi},
  author={Rao, Zhicheng and Li, Hang and Zhang, Tiantian and Tian, Shangjie and Li, Chenghe and Fu, Binbin and Tang, Cenyao and Wang, Le and Li, Zhilin and Fan, Wenhui and others},
  journal={Nature},
  volume={567},
  number={7749},
  pages={496--499},
  year={2019},
  doi={10.1038/s41586-019-1031-8},
  publisher={Nature Publishing Group UK, London}
}

@article{chen2022classical,
  title={Classical non-Abelian braiding of acoustic modes},
  author={Chen, Ze-Guo and Zhang, Ruo-Yang and Chan, Che Ting and Ma, Guancong},
  journal={Nature Physics},
  volume={18},
  number={2},
  pages={179--184},
  year={2022},
  doi={10.1038/s41567-021-01431-9},
  publisher={Nature Publishing Group UK, London}
}

@article{lu2025experimental,
  title={Experimental realization of special-unitary operations in classical mechanics by nonadiabatic evolutions},
  author={Lu, Congwei and Wang, Xulong and Ma, Guancong},
  journal={Physical Review Letters},
  volume={135},
  number={2},
  pages={027201},
  year={2025},
  doi={10.1103/24zr-pl3m},
  publisher={APS}
}

@article{kramers1941statistics,
  title={Statistics of the two-dimensional ferromagnet. Part I},
  author={Kramers, Hendrik A and Wannier, Gregory H},
  journal={Physical Review},
  volume={60},
  number={3},
  pages={252},
  year={1941},
  doi={10.1103/PhysRev.60.252},
  publisher={APS}
}

\section{End Matter}

\subparagraph{Coupling conditions for hidden symmetry}

Two isolated dual networks can be coupled without breaking hidden symmetry by pairing a spring joining node $i^a$ to $j^b$ with one joining $i^b$ to $j^a$. The coupling Hamiltonian is
\begin{equation}
\begin{aligned}
H_c(\mathbf X)
&=\frac12\sum_{(i\ge j)}\lambda'_{ij}
\left[ \big((\mathbf u_i^a-\mathbf u_j^b)
\cdot\mathbf e_{i^a j^b}\big)^2 
+\big((\mathbf u_i^b-\mathbf u_j^a)
\cdot\mathbf e_{i^b j^a}\big)^2  \right]  \\  
&=\frac12\mathbf X^\top\mathcal D_c\mathbf X,
\end{aligned}
\label{eq:Hc}
\end{equation}
where $\lambda'_{ij}$ is the stiffness of the spring pair. Under $\hat U$, the displacements transform as $\mathbf u_i^a\mapsto-\hat t_i^\top\mathbf u_i^b$ and $\mathbf u_i^b\mapsto\hat t_i\mathbf u_i^a$. The two longitudinal extensions are exchanged up to signs if the spring directions satisfy
\begin{equation}
\mathbf e_{i^a j^b}
=\mp\hat t_j\mathbf e_{i^b j^a}
=\pm\hat t_i^\top \mathbf e_{i^b j^a},
\label{eq:coupling_direction_condition}
\end{equation}
with the upper or lower signs chosen consistently.
Taking the outer product of the two expressions for $\mathbf e_{i^a j^b}$ yields Eq.~\eqref{eq:coupling_matrix_condition}. Substitution gives
\begin{equation}
\begin{aligned}
(\mathbf u_i^a-\mathbf u_j^b)\cdot\mathbf e_{i^a j^b}
&\xrightarrow{\hat U}
\mp(\mathbf u_i^b-\mathbf u_j^a)\cdot\mathbf e_{i^b j^a},\\
(\mathbf u_i^b-\mathbf u_j^a)\cdot\mathbf e_{i^b j^a}
&\xrightarrow{\hat U}
\pm(\mathbf u_i^a-\mathbf u_j^b)\cdot\mathbf e_{i^a j^b}.
\end{aligned}
\label{eq:coupling_extensions_exchange}
\end{equation}
The two spring energies are thus exchanged, so $H_c(\hat U\mathbf X)=H_c(\mathbf X)$. For $i\ne j$, this invariance and $\hat U\mathcal D_0\hat U^{-1}=\mathcal D_0$ imply
\begin{equation}
\hat U(\mathcal D_0+\mathcal D_c)\hat U^{-1}
=\mathcal D_0+\mathcal D_c.
\label{eq:coupled_hidden_symmetry}
\end{equation}

Let $i'$ and $j'$ denote the other endpoints of internal bonds attached to nodes $i$ and $j$, respectively. Their directions obey $\mathbf e_{i^b i^{\prime b}}=\hat t_i\mathbf e_{i^a i^{\prime a}}$ and $\mathbf e_{j^b j^{\prime b}}=\hat t_j\mathbf e_{j^a j^{\prime a}}$. Hence,
\begin{equation}
\begin{aligned}
\left|\mathbf e_{i^a j^b}\cdot
\mathbf e_{i^a i^{\prime a}}\right|
&=
\left|\mathbf e_{i^b j^a}\cdot
\mathbf e_{i^b i^{\prime b}}\right|,\\
\left|\mathbf e_{i^a j^b}\cdot
\mathbf e_{j^b j^{\prime b}}\right|
&=
\left|\mathbf e_{i^b j^a}\cdot
\mathbf e_{j^a j^{\prime a}}\right|.
\end{aligned}
\label{eq:equal_coupling_angles}
\end{equation}
This establishes the bond-angle equalities in Fig.~\ref{fig1}(b). The corresponding dihedral angles must also be equal.

When $i=j$, the paired springs constrain two corresponding nodes instead of four.
Equation~\eqref{eq:coupling_direction_condition} then requires
\begin{equation}
(\hat t_i+\hat t_i^\top)\mathbf e_{i^b i^a}=0.
\label{eq:same_node_coupling_condition}
\end{equation}
For a proper 3D rotation, a nonzero solution exists only
when $\hat t_i$ is a $\pi/2$ rotation. The allowed directions
lie in the plane perpendicular to its rotation axis.
Within this plane, $\hat t_i^\top=-\hat t_i$, so the two spring directions are related by a $\pi/2$ rotation.

\subparagraph{Semiclassical and molecular dynamics simulations}
the Euler--Lagrange equation for the equation of motion
for the normalized packet center $\mathbf R^w$  is~\cite{culcer2005coherent,fruchart2020dualities},
\begin{equation}
\frac{dR^w_i}{d\tau}
=T_0\partial_{q_i}\omega
+\sum_j\dot q_j\,\boldsymbol c^\dagger\mathcal F_{ij}\boldsymbol c.
\label{eq:SI_wavepacket_center}
\end{equation}
The first term on the right represents the group velocity, while the second term is the Berry-curvature correction which depends on the instantaneous pseudospin $\boldsymbol c$ with $\mathcal F_{ij}$ the non-Abelian Berry curvature.

In our molecular dynamic simulation, we adjust the spring constants of the self-dual stacked kagome  to isolate a vibrational doublet. Isotropic springs tether the nodes to fixed supports, with equal stiffness for all six nodes in a cell. A static spatial modulation about the uniform stiffness  steers the
packet~\cite{fruchart2020dualities}. Each stiffness profile is
periodic along the propagation direction and quadratic in the
transverse one along the trajectories. We integrate Newton's equations 
using the velocity-Verlet algorithm~\cite{swope1982computer}. A moving
window~\cite{davis2022moving}
with absorbing boundaries follows the packet through the fixed
stiffness field. See SM~\cite{supmat} for the details of simulation.

\subparagraph{Tight-binding realization of hidden symmetry}
The general tight-binding Hamiltonian of an isolated system $a$ is
\begin{equation}
\hat H_a=
\sum_{i,j}
\hat{\mathbf c}_{i,a}^{\dagger}
[H_a]_{ij}
\hat{\mathbf c}_{j,a},
\label{eq:TB_HA_general}
\end{equation}
where $\hat{\mathbf c}_{i,a}$ and $\hat{\mathbf c}_{i,a}^{\dagger}$ are the annihilation and creation operators for local states at site $i$, respectively. The matrix $H_a$ contains diagonal on-site energies and off-diagonal hopping (transfer) integrals between localized orbitals.

If the system is isospectral under local unitary transformations $\hat T=\bigoplus_i\hat t_i$, a dual partner $b$ can be constructed with Hamiltonian
\begin{equation}
\hat H_b = \sum_{i,j} \hat{\mathbf c}_{i,b}^{\dagger} [H_b]_{ij} \hat{\mathbf c}_{j,b},
\label{eq:TB_isospectral}
\end{equation}
with the Hamiltonian matrix satisfying
\begin{equation}
H_b =\hat T H_a^*\hat T^\dagger
\end{equation}
or more explicitly,
\begin{equation}
[H_b]_{ij}
=\hat t_i[H_a]_{ij}^{*}\hat t_j^\dagger.
\label{eq:TB_partner_blocks}
\end{equation}
The combined Hamiltonian matrix of the two uncoupled systems is
\begin{equation}
H_0=
\begin{pmatrix}
H_a&0\\
0&H_b
\end{pmatrix},
\label{eq:TB_uncoupled}
\end{equation}
which commutes with the hidden-symmetry operator $\mathcal U$:
\begin{equation}
\mathcal U H_0 \mathcal U^{-1} = H_0,
\label{eq:TB_uncoupled_symmetry}
\end{equation}
with 
\begin{equation}
\mathcal U =
\begin{pmatrix}
0&-\hat T^\top\\
\hat T&0
\end{pmatrix}\mathcal K,
\label{eq:TB_hidden_operator}
\end{equation}
where  $\mathcal U^2=-I$.

Suppose systems $a$ and $b$ are coupled through the Hamiltonian
\begin{equation}
\hat H_c=
\sum_{i,j}
\left(
\hat{\mathbf c}_{i,a}^{\dagger}
[H_{ab}]_{ij}
\hat{\mathbf c}_{j,b}
+\mathrm{H.c.}
\right).
\label{eq:TB_coupling_operator}
\end{equation}
The full Hamiltonian $H=H_0+H_c$ has the matrix
\begin{equation}
H=
\begin{pmatrix}
H_a&H_{ab}\\
H_{ab}^{\dagger}&H_b
\end{pmatrix}.
\label{eq:TB_coupled}
\end{equation}
Preserving the hidden symmetry $\mathcal U$ requires
\begin{equation}
H_{ab}=-\hat T^\top H_{ab}^\top\hat T^\dagger,
\label{eq:TB_coupling_condition}
\end{equation}
or more explicitly,
\begin{equation}
[H_{ab}]_{ji}
=-\hat t_j^\top[H_{ab}]_{ij}^\top\hat t_i^\dagger.
\label{eq:TB_partner_hopping}
\end{equation}
A hopping between $i^a$ and $j^b$ is thus paired with one between $j^a$ and $i^b$. For fixed $\hat T$, $H_{ab}$ can be chosen independently of $H_a$, subject to Eq.~\eqref{eq:TB_coupling_condition}. Unlike in mechanical systems, where coupling contributes to both diagonal and off-diagonal blocks of $\mathcal D_c$, the tight-binding coupling condition is less restrictive and simpler.

For a periodic system, the Hamiltonian at each reduced Bloch momentum $\mathbf q$ satisfies
\begin{equation}
\mathcal U H(\mathbf q)
\mathcal U^{-1}
=H(\mathbf q).
\label{eq:TB_Bloch_symmetry}
\end{equation}
The bands form degenerate pairs throughout the Brillouin zone.

\begin{figure}[htbp]
	\centering
	\begin{tabular}{c}
		\resizebox{80 mm}{!}{\includegraphics[trim=0.0in 0.0in 0.0in 0.0in]{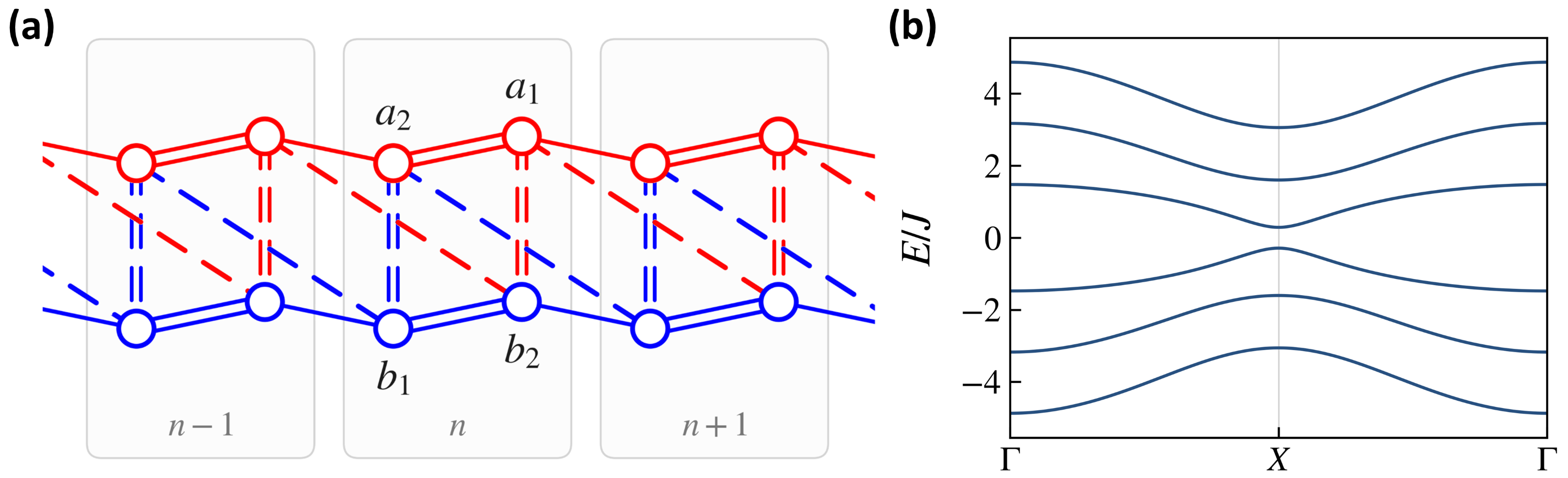} }
	\end{tabular}
	\caption{(\textbf{a}) Coupled dual SSH chain model, where solid lines show
		hoppings within the $a$ and $b$ chains; dashed lines show their coupling.
		Red and blue denote paired hoppings.
		(\textbf{b}) Bands along $\Gamma$--$X$--$\Gamma$, all twofold degenerate.
		Here, $V=\operatorname{diag}(1,2,3)$ and
		$V_c=\left(\begin{smallmatrix}
		0&1&0\\
		1&0&1\\
		0&1&0
		\end{smallmatrix}\right)$.
	}\label{fig4}
\end{figure}

\subparagraph{A coupled dual SSH chain model}
Consider an SSH-like periodic chain $a$ with two sites $a_1,a_2$ per unit cell, each carrying three localized orbitals [Fig.~\ref{fig4}(a)].  Its
Bloch Hamiltonian at reduced momentum $q$ takes the general form
\begin{equation}
H_a(q)=J
\begin{pmatrix}
0&I+e^{-iq}V\\
I+e^{iq}V&0
\end{pmatrix},
\label{eq:TB_chain_a}
\end{equation}
where $J$ is a real hopping amplitude, $I$ is the identity matrix, and $V$ is an arbitrary real diagonal matrix of intercell hopping amplitudes.

The local unitary transformation $\hat T=\hat t_1\bigoplus\hat t_2$ consists of two single-site transformations,
\begin{equation}
\hat t_1=\operatorname{diag}(1,-1,-1),
\qquad
\hat t_2=\operatorname{diag}(-1,1,-1),
\label{eq:TB_chain_rotations}
\end{equation}
which define a dual partner $b$ with Bloch Hamiltonian
\begin{equation}
\begin{aligned}
H_b(q) = \hat T H_a^*\hat T^\dagger  = 
J  \begin{pmatrix}
0&{\hat S}+e^{iq} {\hat S} V \\
{\hat S}+e^{-iq} {\hat S} V&0
\end{pmatrix},
\label{eq:TB_chain_b}
\end{aligned}
\end{equation}
where $\hat S=\hat t_1\hat t_2^\top=\operatorname{diag}(-1,-1,1)$. Equation~\eqref{eq:TB_hidden_operator} gives the hidden-symmetry operator for chains $a$ and $b$:
\begin{equation}
\mathcal U_{\rm t}=
\begin{pmatrix}
0&0&-\hat t_1^\top&0\\
0&0&0&-\hat t_2^\top\\
\hat t_1&0&0&0\\
0&\hat t_2&0&0
\end{pmatrix}\mathcal K.
\label{eq:TB_chain_hidden_operator}
\end{equation}

Assuming intracell hopping $J$   and intercell hopping $JV_c$ between chain $a$ and chain $b$, the coupling matrix satisfying Eq.~\eqref{eq:TB_partner_hopping} can be obtained as
\begin{equation}
H_{ab}(q)=J
\begin{pmatrix}
0&I+e^{-iq}V_c\\
-\hat t_2^\top(I+e^{-iq}V_c^\top)\hat t_1^\top&0
\end{pmatrix},
\label{eq:TB_chain_coupling}
\end{equation}
where $V_c$ is an arbitrary real matrix of intercell hopping amplitudes. Figure~\ref{fig4}(a) shows the coupled dual SSH chains, whose twelve bands form six degenerate pairs [Fig.~\ref{fig4}(b)]. Such a model could be realized in quantum systems, e.g., on a cold-atom platform~\cite{osterloh2005cold,goldman2013realizing}.

\end{document}